\documentclass[runningheads]{llncs}
\usepackage[T1]{fontenc}
\usepackage{graphicx}
\usepackage{booktabs}
\usepackage{xspace}
\usepackage{hyperref}
\usepackage{color}
\usepackage{tikz}
\usetikzlibrary{arrows,arrows.meta,calc}
\definecolor{gfyellow}{HTML}{FFFF00}
\definecolor{gfblue}{HTML}{000080}
\definecolor{gfpink}{HTML}{FF99CC}
\tikzset{
  graffoo/.style={font=\sffamily\scriptsize, line width=0.5pt},
  gcls/.style={draw, fill=gfyellow, rounded corners=1.5pt, inner xsep=2.5pt, inner ysep=2pt, minimum height=4.6mm},
  gind/.style={circle, draw, line width=0.9pt, fill=gfpink, minimum size=2.8mm, inner sep=0pt},
  gax/.style={draw, -{Straight Barb[length=1.4mm, width=2mm]}},
  gop/.style={draw=gfblue, {Circle[length=1.3mm]}-{Latex[length=1.8mm, width=1.5mm]}},
  gopf/.style={gop, densely dotted},
  glab/.style={fill=white, inner sep=0.8pt, align=center},
  gplab/.style={glab, text=gfblue},
}
\tikzset{gname/.style={inner sep=1pt, fill=white, fill opacity=0.85, text opacity=1}}

\usepackage{pifont}
\usepackage{tabularx}

\DeclareUrlCommand\codeurl{\urlstyle{tt}}
\DeclareRobustCommand{\code}[1]{\codeurl{#1}}
\newcommand{\cliso}{CliSO\xspace}

\begin{document}

\title{CliSO: An Ontology for Climate Services, from Climate Data to Hazards, Impacts and Risk}
\titlerunning{CliSO: An Ontology for Climate Services}

\author{Miguel Ceriani\orcidID{0000-0002-5074-2112} \and Andrea Giovanni Nuzzolese\orcidID{0000-0003-2928-9496} \and Vito Trianni\orcidID{0000-0002-9114-8486}}
\authorrunning{M. Ceriani et al.}
\institute{CNR, Institute of Cognitive Sciences and Technologies, Rome, Italy\\
\email{miguel.ceriani@cnr.it, andrea.nuzzolese@istc.cnr.it, vito.trianni@cnr.it}}

\maketitle

\begin{abstract}
Climate services turn climate data into information for decisions on adaptation and risk
management. This requires connecting kinds of knowledge that data portals, metadata
standards and domain vocabularies keep apart: the datasets produced by chains of
simulations, downscalings and statistical transformations; the variables and indices
they provide; the climate phenomena and hazards that these quantify; and the assets,
vulnerabilities and impacts that a risk assessment considers. We present the Climate
Services Ontology (CliSO), an OWL ontology aligned with DOLCE+DnS Ultralite that covers
these aspects in one model. CliSO describes climate projections and observational datasets through the processes
that produce them: projections with the models they use and the emission scenarios or global
warming levels they refer to; observations with the phenomena they record and their use as
baselines and for bias correction. It relates climate phenomena and hazard types to the
indicators that characterise them, represents the potential impacts of hazards on assets,
given their vulnerabilities, and models the risks, requests and assessments of a climate
service. CliSO builds on VDS (Variables and Dimensional Spaces), an ontology of variables
and datasets that co-evolved with it. We describe the evolution of VDS and its alignments with standard vocabularies. Both ontologies
were developed with the eXtreme Design methodology together with climate service experts,
and their competency questions are verified on the Climate Change Knowledge Graph, which
describes about 616,000 datasets of CMIP5, CORDEX and UKCP18 projections, and on example
data. Both are published under CC BY 4.0 with persistent IRIs and Zenodo releases.

\textbf{Resource type:} Ontology.
\textbf{License:} CC BY 4.0.
\textbf{DOI:} \href{https://doi.org/10.5281/zenodo.24715700}{10.5281/zenodo.24715700} (CliSO),
\href{https://doi.org/10.5281/zenodo.24715690}{10.5281/zenodo.24715690} (VDS).
\textbf{URL:} \url{https://w3id.org/cliso}, \url{https://w3id.org/vds}.

\end{abstract}

\section{Introduction}\label{sec:intro}

Climate services turn the results of climate research into information that supports decisions on adaptation and on the management of climate-related risks~\cite{hewitt2012developing,vaughan2014climate}.
A typical request comes from an organisation that wants to know how a hazard, such as heatwaves or river floods, may affect what it values (its assets) in a given area and over a given time horizon.
Answering it involves a chain of knowledge that is rarely kept in one place.
Starting from the assets and their vulnerabilities, a provider identifies the hazards that may cause the impacts of concern; from the hazards it moves to the indices and variables that quantify them; from these to the datasets that provide them, which are produced by chains of global simulations, regional and local downscalings, and statistical transformations under alternative emission scenarios or global warming levels, and compared with observations of the recent climate (Section~\ref{sec:background}); and back to an assessment of the risk~\cite{ipcc2023syr}.

The data side of this chain is documented by the climate modelling community with care, but in resources built for producing and validating data rather than for relating it: controlled vocabularies and conventions for the variables~\cite{hassell2017cfdatamodel,juckes2020datarequest}, documentation of models and experiments~\cite{lawrence2012cim,pascoe2020documenting}, and faceted search over the datasets of each project~\cite{cinquini2014esgf}.
Whether a regional simulation downscales a given global one, whether a national product regrids another project's data, or which indices quantify a hazard, is recorded in identifiers and documents rather than in queryable form.
The risk side is even less structured: hazards, impacts, exposure and vulnerability are defined by assessment frameworks~\cite{ipcc2023syr} and hazard classifications~\cite{undrr2020hazard}, but they are not connected to the data that a climate service uses.
Semantic resources on climate cover parts of this space---observational data~\cite{wu2022linkclimate,yousaf2026eobs}, hazards and their effects on places~\cite{janowicz2022kwg}, climate models in the literature~\cite{acharya2026ontology}---but, to our knowledge, none connects the production of climate data with the hazards they quantify and the risks they inform.

This paper presents the \emph{Climate Services Ontology} (\cliso), an OWL ontology that covers this chain in a single model, and \emph{VDS} (Variables and Dimensional Spaces), the ontology of variables and datasets on which \cliso is based and with which it has co-evolved.
Both are based on DOLCE+DnS Ultralite (DUL)~\cite{gangemi2002sweeteningDOLCE} and were developed with the eXtreme Design methodology~\cite{presutti2009extreme} together with climate service experts of the UK Met Office.
The contributions are the following.
\begin{itemize}
  \item \emph{\cliso}, with two parts:
  the production of climate data (projections, the simulations, downscalings and transformations that produce them, the models they use, and the scenarios and warming levels they refer to; observational datasets and their use as baselines and references for bias correction);
  and the knowledge of climate services that relates these data to decisions (climate phenomena and hazard types with their indicators, the impacts they can cause on assets, the vulnerabilities of assets, and the risks, requests and assessments of a climate service).
  \item \emph{The evolution of VDS} beyond its first published description~\cite{ceriani2026dataonto}: deterministic and random variables with their probabilistic representations, anomalies with respect to baselines, transformations between variables, and units of measure as value spaces, each motivated by climate data, and its \emph{alignments} (OWL axioms with PROV-O, OWL-Time, GeoSPARQL, DCAT, the RDF Data Cube vocabulary and QUDT, and SKOS mappings with SOSA/SSN).
  \item \emph{Requirements and evaluation}: competency questions (CQs) traced to the stories of a running example, verified with SPARQL on the Climate Change Knowledge Graph (CCKG)~\cite{ceriani2026cckg}, which uses both ontologies to describe the projections of three major projects, CMIP5, CORDEX-CMIP5 and UKCP18 (Section~\ref{sec:background}), and on example data for the parts that the CCKG does not populate; logical consistency, pitfall scanning, and use in a decision support system.
\end{itemize}
Both ontologies are published under CC~BY~4.0 at persistent IRIs (\url{https://w3id.org/cliso}, \url{https://w3id.org/vds}), with documentation and versioned releases archived on Zenodo~\cite{cliso2026zenodo,vds2026zenodo}.

\section{Background and Related Work}\label{sec:related}

\subsection{Climate Projections and Observations}\label{sec:background}

A \emph{climate model} simulates the climate system on a three-dimensional grid, and a \emph{simulation} runs it under given assumptions: for the future, an \emph{emission scenario}, such as the representative concentration pathways (RCPs; RCP8.5 is a high-emission one) and the shared socioeconomic pathways (SSPs).
Its output, a \emph{projection}, consists of gridded datasets, each giving a variable, such as the daily maximum near-surface temperature, over space and time.
A \emph{downscaling} refines a projection over a region, with a finer regional model driven at its boundaries by a global simulation, whose cells are of the order of 100\,km (dynamical downscaling), or with statistical relations to local data (statistical downscaling); regional projections can be downscaled again, to a few kilometres, with convection-permitting models.
Simulations are run in \emph{ensembles}, which sample uncertainty and can be combined into probabilistic projections; projections can also be given at a \emph{global warming level}, such as 2\,°C above pre-industrial temperatures, whenever it is reached.
\emph{Observational datasets}, from stations, satellites or reanalyses (observations combined with a model), describe the past climate, provide the baselines of projected changes (anomalies), and are the references for bias correction.
From these data, climate services derive \emph{climate indices}, such as the number of tropical nights, which quantify hazards such as heatwaves.
Projections are coordinated by projects.
The Coupled Model Intercomparison Project (CMIP) defines, in phases (CMIP5, CMIP6, CMIP7), the experiments that modelling centres run and, in the CMIP tables, the variables they provide; the Coordinated Regional Climate Downscaling Experiment (CORDEX) downscales CMIP simulations over regions (CORDEX-CMIP5 from CMIP5); and national products, such as the UK Climate Projections 2018 (UKCP18) of the Met Office, combine global, regional, local and probabilistic projections.
CMIP and CORDEX data are distributed by the Earth System Grid Federation (ESGF), following the Climate and Forecast (CF) conventions.

\subsection{Related Work}

\begin{table}[t]
\centering
\caption{Coverage of the requirements by related resources: \ding{51} covered, (\ding{51}) partly, -- not covered. Resources that cover the requirements on content (SIM to OBS) only marginally, such as the standard vocabularies and the sectoral ontologies, are not shown.}\label{tab:related}
\small
\setlength{\tabcolsep}{3pt}
\newcommand{\y}{\ding{51}}\newcommand{\p}{(\ding{51})}\newcommand{\n}{--}
\resizebox{\textwidth}{!}{\begin{tabular}{@{}lccccccccc|ccc@{}}
\toprule
Resource & SIM & DS & SER & LIN & VAR & DER & HAZ & RISK & OBS & OWL & REU & MNT \\
\midrule
CF, CMIP data request~\cite{hassell2017cfdatamodel,juckes2020datarequest} & \n & \p & \y & \n & \y & \p & \n & \n & \n & \n & \n & \y \\
CIM / ES-DOC~\cite{lawrence2012cim,pascoe2020documenting} & \p & \p & \n & \p & \n & \n & \n & \n & \n & \p & \p & \n \\
ESGF~\cite{cinquini2014esgf} & \p & \p & \p & \p & \p & \n & \n & \n & \p & \n & \n & \y \\
EMD~\cite{hassell2025emd} & \p & \n & \n & \n & \n & \n & \n & \n & \n & \n & \n & \y \\
LinkClimate / CA~\cite{wu2022linkclimate,10282269} & \n & \n & \p & \n & \p & \n & \n & \n & \n & \p & \y & \n \\
EOBS-KG~\cite{yousaf2026eobs} & \n & \n & \p & \n & \p & \n & \n & \n & \n & \y & \y & \y \\
ClimateKG~\cite{acharya2026ontology} & \p & \n & \n & \p & \p & \n & \n & \n & \n & \p & \n & \y \\
KnowWhereGraph~\cite{janowicz2022kwg} & \n & \n & \p & \n & \p & \n & \p & \p & \p & \y & \y & \p \\
beAWARE~\cite{kontopoulos2018ontology} & \n & \n & \n & \n & \p & \n & \y & \p & \p & \y & \n & \n \\
\midrule
\cliso + VDS (this paper) & \y & \y & \y & \y & \y & \y & \y & \y & \y & \y & \y & \y \\
\bottomrule
\end{tabular}}
\end{table}

We consider the resources that a climate service could use to answer the questions of Section~\ref{sec:intro}, and compare them against requirements that group the CQs of Section~\ref{sec:design} (Table~\ref{tab:related}).
The requirements on content are:
\emph{SIM}, simulations, with their models, institutions, experiments, emission scenarios and global warming levels (CQ1--CQ3, CQ10, CQ11, CQ21);
\emph{DS}, datasets of projections and observations, with their coverage, grids and resolutions (CQ12, CQ15, CQ33);
\emph{SER}, series, a uniform representation of outputs as one variable on one grid, comparable across projects and with observations (CQ4, CQ5, CQ11, CQ12);
\emph{LIN}, the lineage of projections and observational datasets, through downscaling chains, transformations and the processes that produced them (CQ13, CQ14, CQ21, CQ22, CQ33, CQ35);
\emph{VAR}, the identification of variables and indices (CQ4, CQ5, CQ9, CQ23);
\emph{DER}, the derivations between variables, namely specialisation, computation of indices, anomalies, changes of unit or sign, probabilistic representations (CQ5, CQ6, CQ18--CQ20);
\emph{HAZ}, the link from hazards to their indicators, and the causation between types of phenomena (CQ7, CQ8, CQ24, CQ28);
\emph{RISK}, the concepts of risk assessment, namely impacts, assets, vulnerabilities, risks, requests and assessments (CQ25--CQ31);
\emph{OBS}, observations related to projections and events, as recorded phenomena, baselines of anomalies and references for bias correction (CQ32, CQ34, CQ35).
Three requirements concern structure and sustainability: \emph{OWL}, a formalisation as an OWL ontology; \emph{REU}, the reuse of standard vocabularies and patterns, with explicit alignments; and \emph{MNT}, maintenance (a substantive update in the last two years, excluding automated dependency updates).

\emph{Community metadata.}
The CF conventions define the standard names of variables, also published in SKOS by the Vocabulary Server of the UK Natural Environment Research Council,\footnote{\url{https://vocab.nerc.ac.uk/collection/P07/current/}} and a data model for the content of files~\cite{hassell2017cfdatamodel}; the CMIP data request~\cite{juckes2020datarequest} and the tables derived from it define the variables required from the models.
The Common Information Model (CIM) and the Earth System Documentation project (ES-DOC)~\cite{lawrence2012cim,pascoe2020documenting} document models, experiments and simulations of the CMIP phases, and ESGF~\cite{cinquini2014esgf} indexes their datasets with controlled vocabularies.
ES-DOC has had no substantive update since 2024; for CMIP7, models are described by the shorter Essential Model Documentation (EMD)~\cite{hassell2025emd}.
These are the authoritative references for SIM and VAR within each project, and the CCKG maps several of them; but they are not designed to relate entities across projects (LIN) or to hazards and risks (HAZ, RISK).

\emph{Knowledge graphs of climate data.}
LinkClimate~\cite{wu2022linkclimate}, based on the Climate Analysis (CA) ontology~\cite{9553547,10282269}, publishes observational climate data reusing SOSA/SSN, QUDT and WGS84; EOBS-KG~\cite{yousaf2026eobs} represents gridded observations of Europe as observations of grid cells.
Both contain the data values and concern observations, whereas \cliso describes datasets, mostly projections, and their production.
ClimateKG~\cite{acharya2026ontology} and the related graphs of the same group~\cite{adamu2025querying} describe CMIP6 models, experiments and variables, enriched with statements extracted from the literature, and relate regional models to the global models driving them, at the level of models rather than of simulations and datasets.
KnowWhereGraph~\cite{janowicz2022kwg,shimizu2025kwgontology} integrates observed hazards and their impacts on places at a large scale, on a global grid; its disaster ontology models elements at risk, exposure and vulnerability~\cite{stephen2023dpo}, but neither projections nor the indicators of hazards.

\emph{Ontologies of climate-related knowledge.}
Domain ontologies have been proposed for climate-smart agriculture~\cite{9519380}, the social and geological aspects of climate change~\cite{10.1007/978-3-030-71187-0_104}, crisis management for climate-related disasters (the beAWARE ontology~\cite{kontopoulos2018ontology}), which links types of disaster to climate parameters, impacts and each other, the provenance of the US National Climate Assessment~\cite{MA2014191}, and water and health data~\cite{lippolis2025water}.
They address specific sectors or processes and do not model climate data and their production; the first two include climate impacts, but not their link to hazard indicators and datasets.

\emph{Standard vocabularies.}
SOSA/SSN~\cite{w3c2017ssn} models observations, sensors and observable properties; the RDF Data Cube vocabulary~\cite{w3c2014qb} and DCAT~\cite{w3c2024dcat3} model statistical datasets and data catalogues; PROV-O~\cite{w3c2013provo} provenance; OWL-Time~\cite{w3c2022time}, GeoSPARQL~\cite{ogc2022geosparql} and QUDT~\cite{qudt2026} time, space and units.
Their relation with VDS is discussed in~\cite{ceriani2026dataonto}; Section~\ref{sec:reuse} describes how both ontologies are aligned with them.

\section{Design}\label{sec:design}

\subsection{Methodology and requirements}

The ontologies were developed in the HACID project (Hybrid Human Artificial Collective Intelligence in Open-Ended Domains), whose climate services use case aimed at supporting experts in answering requests for climate information~\cite{hacidD71}.
We followed eXtreme Design (XD)~\cite{presutti2009extreme}, which builds an ontology by composing ontology design patterns (ODPs)~\cite{gangemi2009ontology} into modules, driven by competency questions (CQs)~\cite{Gruninger1995} that are also the basis of its tests~\cite{Carrriero2019}.
The requirements came from three sources.
First, user research with the UK Met Office, carried out by participatory design~\cite{hacidD71}, produced a scenario of a climate service request and its handling; four past services described by Met Office experts and an inventory of 20 climate service cases were used to check that the concepts cover the requests that arise in practice.
Second, the experts elicited the phases of the climate service process, which include gathering the information on the case: the relevant hazards, the exposure and vulnerability of the assets, the risk tolerance of the client, and the required coverage in space and time.
Third, the data sources to be described---the vocabularies and datasets of CMIP5, CORDEX and UKCP18, and catalogues of climate indices---fixed the requirements on variables, datasets and their production~\cite{hacidD22}.
The ontologies were revised with three domain experts, through regular calls and workshops on successive versions~\cite{hacidD21,hacidD22}; independent experts later used them in the evaluation of the decision support system of HACID (Section~\ref{sec:evaluation}).

To trace the CQs to their use, we present them through a running example.
\emph{The public health team of a local authority in England wants to know how often very hot days and tropical nights could occur in its area by the 2060s under a high-emission scenario, and if global warming reaches 2\,°C; how this would affect the health of its older residents, who are most vulnerable to heat; and how the projections compare with the recent heatwaves recorded in the area. It asks a climate service provider.}
The scenario is decomposed into four stories:
S1, from the hazard to the data (which indices quantify heatwaves, and from which variables they are computed);
S2, selecting the projections (simulations, downscalings, datasets, probabilistic projections at a warming level, and their lineage);
S3, from the assets to the risk (the vulnerability of older residents to heat, the impacts of concern, the risk to be assessed, and the request and assessment);
S4, relating projections and observations (the recorded heatwaves, the observational datasets, and their use as baselines and for bias correction).
Table~\ref{tab:cqs} lists the CQs of each story; the full set, with their SPARQL queries, is online (Section~\ref{sec:availability}).

\subsection{Modules and patterns}

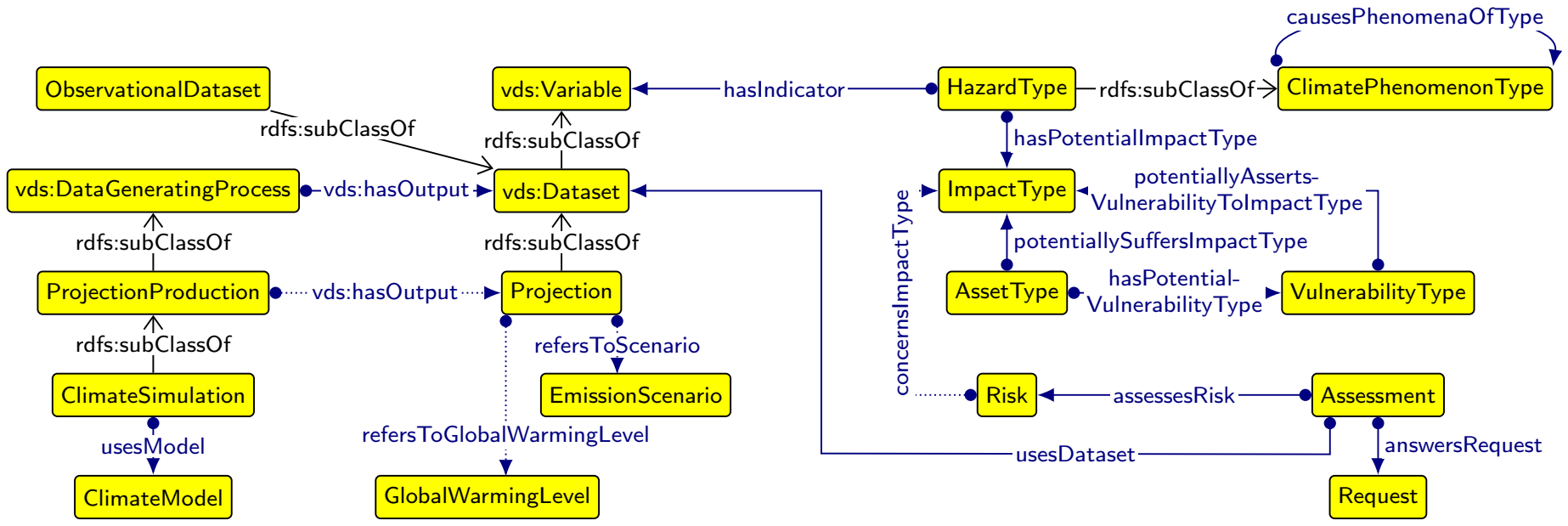
\begin{figure}[t]
\centering
\resizebox{\textwidth}{!}{\begin{tikzpicture}[graffoo]
  \def\xa{1.4} \def\xb{5.8} \def\xc{10.6} \def\xd{14.6}
  \node[gcls] (var)   at (\xb,0)    {vds:Variable};
  \node[gcls] (ds)    at (\xb,-1.1) {vds:Dataset};
  \node[gcls] (proj)  at (\xb,-2.2) {Projection};
  \node[gcls] (scen)  at (6.6,-3.3) {EmissionScenario};
  \node[gcls] (gwl)   at (5.0,-4.4) {GlobalWarmingLevel};
  \node[gcls] (obs)   at (\xa,0)    {ObservationalDataset};
  \node[gcls] (dgp)   at (\xa,-1.1) {vds:DataGeneratingProcess};
  \node[gcls] (prod)  at (\xa,-2.2) {ProjectionProduction};
  \node[gcls] (sim)   at (\xa,-3.3) {ClimateSimulation};
  \node[gcls] (model) at (\xa,-4.4) {ClimateModel};
  \node[gcls] (haz)   at (\xc,0)    {HazardType};
  \node[gcls] (phen)  at (15.0,0)   {ClimatePhenomenonType};
  \node[gcls] (imp)   at (\xc,-1.1) {ImpactType};
  \node[gcls] (asset) at (\xc,-2.2) {AssetType};
  \node[gcls] (vuln)  at (\xd,-2.2) {VulnerabilityType};
  \node[gcls] (risk)  at (\xc,-3.3) {Risk};
  \node[gcls] (ass)   at (\xd,-3.3) {Assessment};
  \node[gcls] (req)   at (\xd,-4.4) {Request};
  \draw[gax] (ds) -- node[glab]{rdfs:subClassOf} (var);
  \draw[gax] (obs.south east) -- node[glab,pos=0.3]{rdfs:subClassOf} (ds.north west);
  \draw[gax] (proj) -- node[glab]{rdfs:subClassOf} (ds);
  \draw[gax] (prod) -- node[glab]{rdfs:subClassOf} (dgp);
  \draw[gax] (sim) -- node[glab]{rdfs:subClassOf} (prod);
  \draw[gax] (haz) -- node[glab]{rdfs:subClassOf} (phen);
  \draw[gop] (dgp) -- node[gplab]{vds:hasOutput} (ds);
  \draw[gopf] (prod) -- node[gplab]{vds:hasOutput} (proj);
  \draw[gop] (sim) -- node[gplab]{usesModel} (model);
  \draw[gopf] (proj.south -| scen.north) ++(-0.2,0) -- node[gplab]{refersToScenario} ++(0,-0.64);
  \draw[gopf] (proj.south -| gwl.north) ++(0.2,0) -- node[gplab,pos=0.75]{refersToGlobalWarmingLevel} ++(0,-1.74);
  \draw[gop] (haz) -- node[gplab]{hasIndicator} (var);
  \draw[gop] (phen.north west) .. controls +(-0.1,0.7) and +(0.1,0.7) .. node[gplab]{causesPhenomenaOfType} (phen.north east);
  \draw[gop] (haz) -- node[gplab,right=1pt]{hasPotentialImpactType} (imp);
  \draw[gop] (asset) -- node[gplab,right=1pt]{potentiallySuffersImpactType} (imp);
  \draw[gop] (asset) -- node[gplab]{hasPotential-\\VulnerabilityType} (vuln);
  \draw[gop] (vuln.north) |- node[gplab,pos=0.75]{potentiallyAsserts-\\VulnerabilityToImpactType} (imp.east);
  \draw[gopf] (risk.west) -- ++(-0.8,0) |- node[gplab,pos=0.25,sloped]{concernsImpactType} (imp.west);
  \draw[gop] (ass) -- node[gplab]{assessesRisk} (risk);
  \draw[gop] (ass) -- node[gplab,right=1pt]{answersRequest} (req);
  \draw[gop] (ass.south west) ++(0.2,0) -- ++(0,-0.4) -- node[gplab]{usesDataset} (8.6,-3.93) -- (8.6,-1.1) -- (ds.east);
\end{tikzpicture}}
\caption{Overview of \cliso and of its relation to VDS, in Graffoo notation~\cite{falco2014graffoo} (default prefix \code{cliso:}): the production of climate data (left) and the knowledge of climate services (right). Solid property arcs have that domain and range; dotted ones are uses with a narrower domain or range. Inverse properties and most subclasses are omitted, and a subclass arrow can skip intermediate classes.}\label{fig:overview}
\end{figure}

The ontology network has three modules based on DUL (Figure~\ref{fig:overview}).
\emph{VDS} is domain independent: it describes variables, the dimensional spaces they take values on, and datasets as finite deterministic variables, with the processes that generate them.
\emph{\cliso} specialises VDS for climate data and adds the knowledge of climate services.
\emph{DnS Workflows}~\cite{dnswf2026zenodo}, a pattern for the operations of a process and the information they handle, describes the climate service process; it is outside the scope of this paper.

Three DUL patterns recur in \cliso.
The \emph{Classification} pattern gives a pair of classes for each notion of risk assessment: the instances (a climate phenomenon, an impact, an asset, a vulnerability) and their types, which are concepts classifying them (e.g., \code{cliso:HazardType} classifies phenomena such as the July 2022 heatwave in the UK).
The types carry the general knowledge, curated as controlled vocabularies (which impact types a hazard type can cause, which vulnerability types an asset type can have), while the instances describe a specific case.
The \emph{Situation} pattern of DnS represents phenomena, impacts, vulnerabilities and risks as situations, which bring together the entities involved (an impact includes the phenomenon, the asset and the area affected).
The \emph{Description} pattern represents climate models, emission scenarios and global warming levels as descriptions, which the simulations use or refer to.

\subsection{Reuse and alignments}\label{sec:reuse}

Both ontologies import DUL, and their classes and properties specialise DUL terms (18 terms of DUL for \cliso, 20 for VDS).
We chose DUL as the backbone, rather than an observation-centred ontology such as SOSA/SSN~\cite{w3c2017ssn}, because most climate data are not observations: a projection is the output of a simulation under assumptions, and a dataset of VDS is a variable defined on dimensional spaces, whatever produced it.
Observations then fit as one kind of data-generating process (Section~\ref{sec:cliso-data}).

The alignments with standard vocabularies concern the terms of VDS, which are not specific to climate; they are published with VDS as a separate module (\url{https://w3id.org/vds/alignments}), so that VDS itself depends only on DUL.
The module states an OWL axiom wherever every instance of a term falls under a term of the other vocabulary and the axioms of both agree, as checked with a reasoner and on the CCKG.
The processes of VDS are PROV-O activities and its datasets entities, with inputs and outputs specialising \code{prov:used}, \code{prov:generated} and \code{prov:wasGeneratedBy}, so that lineage can be queried with PROV-O, which the module imports; instants and temporal intervals are equivalent to those of OWL-Time, points and regions are GeoSPARQL geometries, datasets and data sources are DCAT datasets and distributions, Data Cube data sets are VDS datasets, and units of measure are equivalent to QUDT units; these five vocabularies are outside OWL~2~DL, so their terms are declared, not imported.
Where no axiom holds, the module states SKOS mappings, as annotation properties as is common for mappings between ontologies~\cite{matentzoglu2022sssom}.
\cliso states no alignment besides its use of DUL and VDS.

\section{VDS: Variables, Datasets, and Their Evolution}\label{sec:vds}

VDS was first described in~\cite{ceriani2026dataonto} as the data module of the HACID ontology network, in a version from October 2026.
We recall its core, and then describe what has been added since, which is mostly motivated by the needs of \cliso.

\subsection{Core}

A \code{vds:Variable} is an abstraction that takes values in a set, its dimensional space (\code{vds:hasValuesOn}, e.g., temperatures in kelvin).
A dependent variable depends on other variables (\code{vds:dependsOnVariable}): the daily maximum near-surface temperature of a projection depends on time and on horizontal space.
A \code{vds:DimensionalSpace} is a set of regions; it is continuous or discrete, and a discrete space can be obtained from a continuum by a \code{vds:Quantization}, by sampling points or by binning regions, with a resolution (e.g., a grid of 0.11° or of about 12\,km, or a daily time axis).
Variables are related by specialisation, which restricts the space a variable depends on or takes values in (a dataset over the UK specialises the same variable over the globe), and by derivation (\code{vds:derivedFromVariable}), which relates an index to the variables it is computed from.
A variable can be \emph{aggregating}: it specifies an aggregation along one of its dimensions, without fixing the granularity; the variables of the CMIP tables, such as the daily maximum temperature \code{tasmax}, are of this kind.
A variable is finite if all the spaces it depends on are finite: a finite variable can be stored extensionally, which is what makes a dataset.
Datasets are related to their serialisations (\code{vds:DataSource}) and to the processes that produce or consume them (\code{vds:DataGeneratingProcess}, \code{vds:DataConsumingProcess}, and \code{vds:DataTransformation} for those that do both; \code{vds:hasInput}, \code{vds:hasOutput}).
This representation describes gridded climate data, which are multidimensional arrays, through the variables and spaces of the arrays, without representing their values in RDF.

\subsection{Extensions}

\emph{Deterministic and random variables.}
Climate projections are increasingly probabilistic: the UKCP18 probabilistic projections give, for each place and period, percentiles of the projected change rather than a single value.
VDS now distinguishes deterministic variables, whose value is determined, from random variables, whose value is described by a probability distribution.
A random variable can be the random version of a deterministic one (\code{vds:isRandomVersionOf}), and its distribution can be represented by deterministic variables (\code{vds:isDistributionRepresentationOf}): a probability density or mass function, a cumulative distribution function, a quantile function, or a sample.
The shortcut \code{vds:isProbabilisticRepresentationOf} relates such a representation directly to the deterministic variable whose random version it represents.
A \code{vds:Dataset} is now a variable that is both finite and deterministic: a table of percentiles is a dataset; the random variable it represents is not.
\emph{Example (S2):} the UKCP18 probabilistic projections at 2\,°C of global warming are quantile functions (\code{vds:QuantileFunction}) of the change of \code{tasmax}, which answers CQ20.

\emph{Anomalies.}
Most climate service products express projections as changes with respect to a baseline period.
A \code{vds:Anomaly} is a variable derived from another (\code{vds:isAnomalyOf}, a specialisation of derivation) with respect to a baseline (\code{vds:hasBaseline}, or directly the baseline region, \code{vds:hasBaselineRegion}, e.g., the period 1981--2000); it is absolute (a difference), relative (a ratio) or standardised.
\emph{Example (S2):} the change of \code{tasmax} above is an absolute anomaly with respect to 1981--2000 (CQ18).

\emph{Transformations between variables.}
Variables that represent the same quantity in different ways are related by \code{vds:isLinearTransformationOf} (e.g., a temperature in degrees Celsius and the same in kelvin) and \code{vds:hasOppositeValueOf} (e.g., an upward and a downward flux); \code{vds:hasRescaledVersion} relates a dataset to a version on another grid or region.
These relations let a query find the data for a variable whatever the unit or sign convention, and relate the definitions of a variable that changed between editions of the CMIP tables (CQ19).

\emph{Units of measure and amounts.}
A unit of measure is now a dimensional space (\code{vds:UnitOfMeasure}, equivalent to the intersection of \code{dul:UnitOfMeasure} and \code{vds:DimensionalSpace}): the kelvin is the space of temperatures in kelvin, based on the dimension of temperatures.
A dimensional space adopts a unit (\code{vds:adoptsUnitOfMeasure}), and a region, such as an amount, is measured in one (\code{vds:isMeasuredIn}).
Resolutions, periods and offsets of quantisations are amounts (\code{dul:Amount}) with a number and a unit, so that grids in degrees and in metres can be compared (CQ11); each such property has a datatype counterpart that gives the value as a literal (e.g., \code{vds:hasResolutionValue} with the duration \code{P1D}).

\emph{Temporal intervals.}
A \code{vds:TemporalInterval} is an interval of a temporal space (e.g., a baseline period such as 1981--2000), with its start and end date-times and its duration (\code{vds:hasDurationValue}), which can be given even when the start and end are not.

\section{\cliso: Climate Data and Their Production}\label{sec:cliso-data}

The first part of \cliso describes how climate data, projections and observations, are produced (Figure~\ref{fig:overview}, left).
Its CQs (stories S2 and S4) ask by which simulation, model and institution a projection was produced, under which scenario or warming level, downscaling which other simulation, or derived from which other projection, and which observational datasets provide a variable or serve as baselines and references for bias correction.

\emph{Projections and their production.}
A \code{cliso:Projection} is a dataset (\code{vds:Dataset}) produced to describe the future climate.
Its subclasses distinguish the kind of data offered (single, ensemble, or probabilistic projections) and the kind of reference (scenario-based projections, for an emission scenario over a period, and projections based on a global warming level, which describe the climate when a level of warming is reached, whenever that happens).
A projection is the output (\code{vds:hasOutput}) of a \code{cliso:ProjectionProduction}, a data-generating process of VDS, which is a \code{cliso:ClimateSimulation}, a \code{cliso:ProjectionTransformation} of existing projections, or both (a dynamical downscaling).
The latter is also a data transformation of VDS, with projections as inputs; it includes rescalings (changes of resolution or extent: regridding, aggregation, extraction of a slice), the computation of indices, and statistical transformations, such as those that produce probabilistic projections from ensembles or reframe them at a global warming level.

\emph{Simulations, ensembles and downscalings.}
Simulations are single or ensemble simulations; among the latter, a perturbed-parameter ensemble runs the same model with different parameters, and a model intercomparison experiment (\code{cliso:ClimateModelIntercomparisonExperiment}) is the set of simulations run by different models under the constraints of an experiment of a model intercomparison project (MIP), such as the RCP8.5 experiment of CMIP5.
A downscaling increases the resolution of a projection over a region: a \code{cliso:DynamicalDownscaling} is a simulation with a finer model driven by the output of a coarser one, while a \code{cliso:StatisticalDownscaling} derives a finer projection by statistical methods; both are linked to the production they downscale (\code{cliso:isDownscalingOf}), so that chains of downscalings can be followed (CQ13, CQ14).

\emph{Models, scenarios and warming levels.}
A climate simulation uses one or more climate models (\code{cliso:usesModel}), which are descriptions of the climate system, global, regional or local (the latter including convection-permitting models), maintained by institutions (\code{cliso:isMaintainedBy}).
A simulation or projection refers to an emission scenario (\code{cliso:refersToScenario}), a representative concentration pathway or a shared socioeconomic pathway, or to a global warming level (\code{cliso:refersToGlobalWarmingLevel}).
The variables and coverage of a projection are given with VDS: it depends on spatial and temporal variables, on the grids and periods it covers, and holds specialisations of climate variables.

\emph{Observations.}
Observational datasets are datasets of VDS produced by observational processes: in situ observation, remote sensing, the gridded analysis of station data, or reanalysis, which assimilates observations into a model and is therefore also a simulation, but not a climate simulation, whose outputs are projections.
With this pattern, observational datasets get the same description of variables, coverage and lineage as projections (CQ33); they can provide the baseline of an anomaly (CQ34) and the reference of a bias correction, a statistical transformation of a projection (CQ35); and they can record phenomena (Section~\ref{sec:cliso-risk}), which links past events and their impacts to the data (CQ32).
Sensors and platforms are left to SOSA/SSN~\cite{w3c2017ssn}.

\emph{Example (S2, S4).}
Member 01 of the local projections of UKCP18 is produced by a dynamical downscaling, with the convection-permitting model HadREM3-RA11M of the Met Office Hadley Centre, of a regional simulation with HadREM3-GA7-05, itself a downscaling of a global simulation with HadGEM3-GC3.05, all under RCP8.5 (CQ1, CQ10, CQ13, CQ14).
Its output is a scenario-based projection whose series, one per variable and grid, include the daily maximum near-surface temperature on a grid of 2.2\,km, in degrees Celsius: a linear transformation of \code{tasmax} (CQ11, CQ12).
The probabilistic projections at 2\,°C are produced by a statistical transformation of the probabilistic projections under RCP8.5, which gives their lineage (CQ21, CQ22).
A gridded observational dataset records the July 2022 heatwave in England (Section~\ref{sec:cliso-risk}) and provides the baseline of the anomalies (S4).

\section{\cliso: Phenomena, Hazards, Impacts, and Risk}\label{sec:cliso-risk}

The second part of \cliso relates climate data to the decisions of climate services.
Its concepts follow the risk framework of the Intergovernmental Panel on Climate Change (IPCC)~\cite{ipcc2023syr}, in which risk results from the interaction of hazards with the exposure and vulnerability of what is at risk.
For each notion, \cliso has a class of instances and a class of types (Section~\ref{sec:design}): the types are general knowledge, curated as controlled vocabularies, and the instances belong to a specific phenomenon or climate case.

\emph{Climate phenomena and hazards.}
A \code{cliso:ClimatePhenomenon} is a situation of the climate system at the scale that matters for its effects on people and assets: a heatwave, a drought, a recurring oscillation such as the El Niño--Southern Oscillation.
Its type (\code{cliso:ClimatePhenomenonType}) can cause phenomena of other types (\code{cliso:causesPhenomenaOfType}: a heatwave and a lack of precipitation can cause a drought).
A \code{cliso:HazardType} is a type of phenomenon that can cause harm; it is linked to the variables, typically climate indices, that are its indicators (\code{cliso:hasIndicator}).
This link connects the two parts of the ontology: from a hazard type, the indicators lead through VDS to the variables they are derived from, and from these to the datasets of \cliso that provide them (CQ8, CQ28).

\begin{sloppypar}
\emph{Impacts, assets and vulnerabilities.}
At the level of types, a hazard type can cause types of impact (\code{cliso:hasPotentialImpactType}); a type of asset (\code{cliso:AssetType}: people of a given group, an infrastructure, a crop) can suffer types of impact (\code{cliso:potentiallySuffersImpactType}) and can have types of vulnerability (\code{cliso:hasPotentialVulnerabilityType}), each of which makes it susceptible to types of impact (\code{cliso:potentiallyAssertsVulnerabilityToImpactType}).
These relations answer, without data on any specific case, which hazards an asset type is exposed to and which indicators should be considered for it (CQ25--CQ28).
At the level of instances, a phenomenon has impacts (\code{cliso:hasImpact}), each a situation including the asset affected (\code{cliso:isSufferedImpactOf}), and an asset has vulnerabilities (\code{cliso:hasVulnerability}), situations that hold for that asset and assert its susceptibility to types of impact (CQ29, CQ32).
Impacts are realised: an impact is the effect that a specific phenomenon has had.
\end{sloppypar}

\emph{Risks, requests and assessments.}
In the IPCC framework, impacts are the consequences of realised risks, and a risk is the potential for such consequences~\cite{ipcc2023syr}.
A \code{cliso:Risk} is accordingly a potential impact, but it is not modelled as a kind of impact, because it involves a type of hazard rather than a specific phenomenon (\code{cliso:concernsHazardType}), and a time horizon rather than the time of an event (\code{cliso:hasTimeHorizon}, \code{cliso:refersToScenario}, \code{cliso:refersToGlobalWarmingLevel}, for a period, an emission scenario, or a global warming level).
The other components of the framework are the asset and its area, which make exposure implicit (\code{cliso:concernsAsset}, \code{cliso:concernsArea}); the vulnerabilities of the asset on which the risk depends (\code{cliso:dependsOnVulnerability}); and the consequence, given by the same impact types that classify realised impacts (\code{cliso:concernsImpactType}).
A risk can have a level (\code{cliso:hasRiskLevel}), a region of a qualitative or quantitative scale.
Each risk concerns one impact type, so that the levels of different risks are comparable, and possibly several hazard types, for compound risks.
A \code{cliso:Request} of a climate service concerns assets, an area, hazard and impact types, and a time horizon, and states the risk tolerance of the client on the same scale as risk levels; a \code{cliso:Assessment} answers a request, assesses risks, and uses datasets as evidence (CQ30, CQ31).

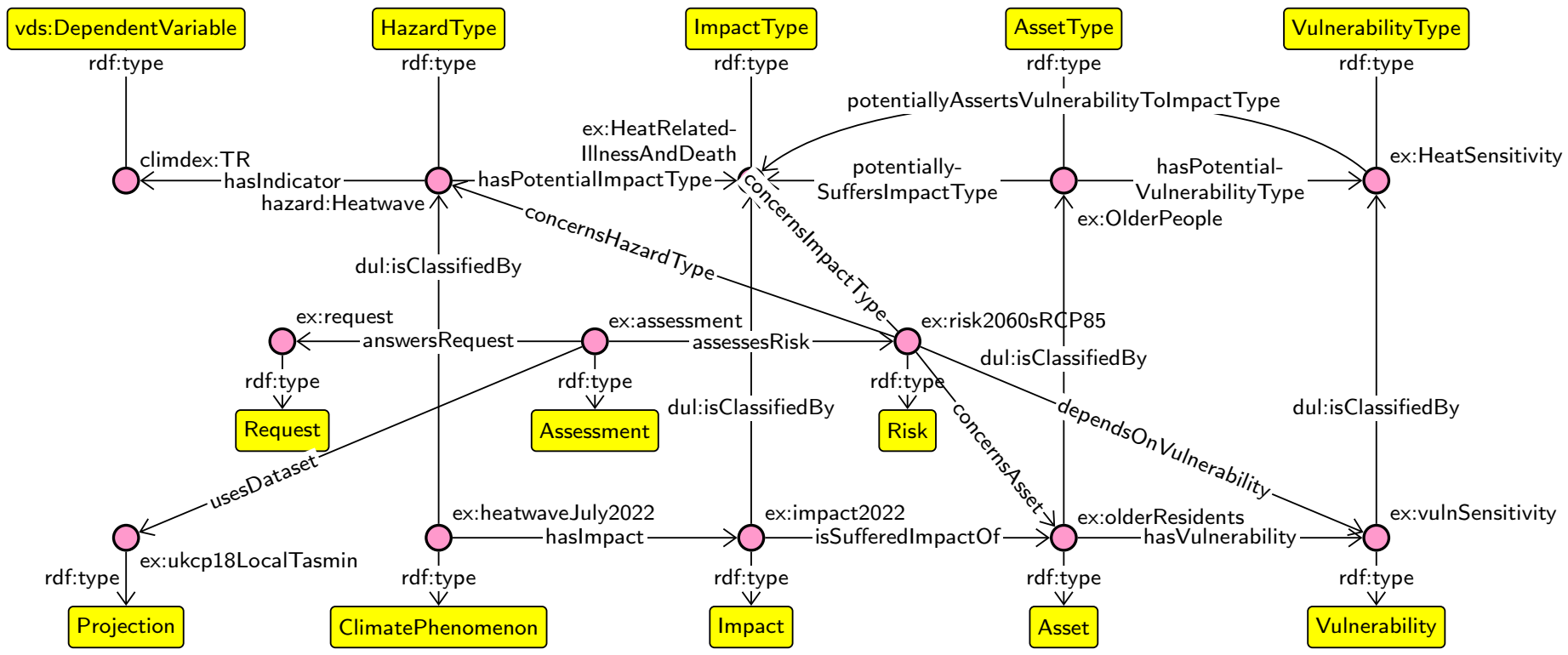
\begin{figure}[t]
\centering
\resizebox{\textwidth}{!}{\begin{tikzpicture}[graffoo]
  \def\xa{0} \def\xb{3.5} \def\xc{7.0} \def\xd{10.5} \def\xe{14.0}
  \def\yt{3.7} \def\yi{2.0} \def\yr{0.2} \def\yrc{-0.8} \def\yj{-2.0} \def\yc{-3.0}
  \node[gcls] (cVar)  at (\xa,\yt) {vds:DependentVariable};
  \node[gcls] (cHaz)  at (\xb,\yt) {HazardType};
  \node[gcls] (cImpT) at (\xc,\yt) {ImpactType};
  \node[gcls] (cAsT)  at (\xd,\yt) {AssetType};
  \node[gcls] (cVuT)  at (\xe,\yt) {VulnerabilityType};
  \node[gind, label={[gname]above right:climdex:TR}] (tr) at (\xa,\yi) {};
  \node[gind, label={[gname]below left:hazard:Heatwave}] (haz) at (\xb,\yi) {};
  \node[gind, label={[gname,align=right,yshift=2pt]above left:ex:HeatRelated-\\IllnessAndDeath}] (impT) at (\xc,\yi) {};
  \node[gind, label={[gname,yshift=-5pt]below right:ex:OlderPeople}] (asT) at (\xd,\yi) {};
  \node[gind, label={[gname]above right:ex:HeatSensitivity}] (vuT) at (\xe,\yi) {};
  \node[gind, label={[gname]above right:ex:request}] (req) at (1.75,\yr) {};
  \node[gind, label={[gname]above right:ex:assessment}] (ass) at (5.25,\yr) {};
  \node[gind, label={[gname]above right:ex:risk2060sRCP85}] (risk) at (8.75,\yr) {};
  \node[gcls] (cReq)  at (1.75,\yrc) {Request};
  \node[gcls] (cAss)  at (5.25,\yrc) {Assessment};
  \node[gcls] (cRisk) at (8.75,\yrc) {Risk};
  \node[gind, label={[gname]below right:ex:ukcp18LocalTasmin}] (ds) at (\xa,\yj) {};
  \node[gind, label={[gname]above right:ex:heatwaveJuly2022}] (phen) at (\xb,\yj) {};
  \node[gind, label={[gname]above right:ex:impact2022}] (imp) at (\xc,\yj) {};
  \node[gind, label={[gname]above right:ex:olderResidents}] (asset) at (\xd,\yj) {};
  \node[gind, label={[gname]above right:ex:vulnSensitivity}] (vuln) at (\xe,\yj) {};
  \node[gcls] (cDs)   at (\xa,\yc) {Projection};
  \node[gcls] (cPhen) at (\xb,\yc) {ClimatePhenomenon};
  \node[gcls] (cImp)  at (\xc,\yc) {Impact};
  \node[gcls] (cAs)   at (\xd,\yc) {Asset};
  \node[gcls] (cVu)   at (\xe,\yc) {Vulnerability};
  \foreach \i/\c in {tr/cVar, haz/cHaz, impT/cImpT, asT/cAsT, vuT/cVuT}
    \draw[gax] (\i) -- node[glab,pos=0.88]{rdf:type} (\c);
  \draw[gax] (ds) -- node[glab,left=1pt]{rdf:type} (cDs);
  \foreach \i/\c in {req/cReq, ass/cAss, risk/cRisk, phen/cPhen, imp/cImp, asset/cAs, vuln/cVu}
    \draw[gax] (\i) -- node[glab]{rdf:type} (\c);
  \draw[gax] (haz) -- node[glab]{hasIndicator} (tr);
  \draw[gax] (haz) -- node[glab]{hasPotentialImpactType} (impT);
  \draw[gax] (asT) -- node[glab]{potentially-\\SuffersImpactType} (impT);
  \draw[gax] (asT) -- node[glab]{hasPotential-\\VulnerabilityType} (vuT);
  \draw[gax] (vuT) .. controls +(-1.3,1.15) and +(1.3,1.15) .. node[glab,pos=0.5]{potentiallyAssertsVulnerabilityToImpactType} (impT);
  \draw[gax] (phen) -- node[glab,pos=0.78]{dul:isClassifiedBy} (haz);
  \draw[gax] (asset) -- node[glab,pos=0.5]{dul:isClassifiedBy} (asT);
  \foreach \i/\t in {imp/impT, vuln/vuT}
    \draw[gax] (\i) -- node[glab,pos=0.35]{dul:isClassifiedBy} (\t);
  \draw[gax] (phen) -- node[glab]{hasImpact} (imp);
  \draw[gax] (imp) -- node[glab]{isSufferedImpactOf} (asset);
  \draw[gax] (asset) -- node[glab]{hasVulnerability} (vuln);
  \draw[gax] (ass) -- node[glab]{answersRequest} (req);
  \draw[gax] (ass) -- node[glab]{assessesRisk} (risk);
  \draw[gax] (ass) -- node[glab,pos=0.72,sloped]{usesDataset} (ds);
  \draw[gax] (risk) -- node[glab,pos=0.62,sloped]{concernsHazardType} (haz);
  \draw[gax] (risk) -- node[glab,pos=0.6,sloped]{concernsImpactType} (impT);
  \draw[gax] (risk) -- node[glab,pos=0.6,sloped]{concernsAsset} (asset);
  \draw[gax] (risk) -- node[glab,pos=0.55,sloped]{dependsOnVulnerability} (vuln);
\end{tikzpicture}}
\caption{Running example, story S3, in Graffoo notation (default prefix \code{cliso:}; individuals from the examples of \cliso). The vocabulary entries (top) are general knowledge; the individuals at the bottom are the case. Area, time horizon, scenario, levels and tolerance are omitted, as are the second risk and a second vulnerability.}\label{fig:risk-example}
\end{figure}

\emph{Example (S1, S3).}
In the CCKG, the hazard type \emph{Heatwave} has 27 indicators, among them the Climdex index of tropical nights (TR), derived from the daily minimum temperature \code{tasmin} (S1; CQ7, CQ8).
In story S3 (Figure~\ref{fig:risk-example}), the asset type \emph{older people} can suffer the impact type \emph{heat-related illness and death}, a potential impact of heatwaves, and has the vulnerability type \emph{heat sensitivity}, which makes it susceptible to that impact type.
The residents aged 75 and over of the area of a local authority are an asset of that type, with a vulnerability of that type.
The July 2022 heatwave in England had an impact on them; a risk of the same impact type, for the same asset, in the 2060s under RCP8.5, is assessed as high, while a second risk at a global warming level of 2\,°C (not shown) is medium.
The assessment answers the request of the local authority, whose tolerance is medium, and uses the local projections of UKCP18 and the probabilistic projections at 2\,°C (S3).

\section{Evaluation}\label{sec:evaluation}

\emph{Competency questions.}
Following XD, each CQ is tested by a SPARQL query: being able to write the query shows that the ontology covers the requirement, and running it on data and obtaining the expected answer shows that the data needed are represented.
Table~\ref{tab:cqs} lists the CQs by story.
The 23 CQs of the stories S1 and S2, and of the climate service process (not discussed here), are verified on the CCKG through its public endpoint, which applies RDFS inference extended with inverse, transitive and equivalent properties~\cite{cckg2026zenodo}; all return the expected answers.
The CCKG has no instances of the concepts of story S3 and S4, which belong to specific climate cases or to sources not yet integrated.
Their CQs are verified on example data for the running example (about 175 triples), which reuse the hazard types, indices and variables of the CCKG and add the case, the risks, and observational datasets: with the OWL~2~RL closure of DUL, VDS and \cliso, all twelve queries return the expected answers, including those that depend on inference (e.g., a reanalysis is found as an observational process, CQ33).
The example data, the queries, a script that runs them and their results are published in the repository of \cliso.

\begin{table}[t]
\centering
\caption{Competency questions by story (abridged). Status: \emph{K}, verified on the CCKG; \emph{E}, verified on the example data (with the CCKG where needed).}\label{tab:cqs}
\scriptsize
\begin{tabularx}{\textwidth}{@{}l>{\raggedright\arraybackslash}Xl@{}}
\toprule
CQ & Question & Status \\
\midrule
\multicolumn{3}{@{}l}{\emph{S1. From the hazard to the data}} \\
CQ7, CQ8 & Which hazard types are represented, and which indices of any catalogue are relevant to a given hazard type? & K \\
CQ4--CQ6, CQ9 & Which CF standard names and variables of the CMIP tables are defined; which indices are relevant to a sector; which indices are equivalent across catalogues? & K \\
CQ19, CQ23 & In which editions of the CMIP tables is a variable defined, under which name, and how are its earlier definitions related to it (change of unit or sign)? & K \\
CQ24 & Which types of phenomena can cause phenomena of a given type? & E \\
\midrule
\multicolumn{3}{@{}l}{\emph{S2. Selecting the projections}} \\
CQ1--CQ3, CQ10 & Which models, institutions, experiments and emission scenarios are represented, and how many simulations use each? & K \\
CQ11, CQ12 & Which simulations refer to a scenario and provide a variable at a given spatial resolution; which of their datasets have a given temporal resolution? & K \\
CQ13--CQ15 & Which downscalings of a global simulation exist, and which chains lead to convection-permitting simulations; which grids cover a region? & K \\
CQ18, CQ20--CQ22 & Which anomalies, probabilistic projections and warming-level projections are available, and from which datasets is a dataset derived? & K \\
\midrule
\multicolumn{3}{@{}l}{\emph{S3. From the assets to the risk}} \\
CQ25--CQ27 & Which types of impact can phenomena of a hazard type cause, and assets of a type suffer, with which types of vulnerability; to which hazard types is an asset type exposed? & E \\
CQ28 & Which indicators, and which datasets providing them, are relevant to the risk of a given impact type for a given asset type? & E \\
CQ29 & Which vulnerabilities does a given asset have, and to which types of impact? & E \\
CQ30, CQ31 & Which assets, area, hazard and impact types, time horizon and risk tolerance does a request concern; which risks does an assessment assess, at which level, using which datasets? & E \\
\midrule
\multicolumn{3}{@{}l}{\emph{S4. Projections and observations}} \\
CQ32 & Which phenomena of a given hazard type are recorded in an area and period, with which impacts, and in which datasets? & E \\
CQ33 & Which observational datasets provide a variable for an area and period, and how were they produced? & E \\
CQ34 & Which observational datasets can provide the baseline of a given anomaly? & E \\
CQ35 & Which projections were bias-corrected against a given observational dataset, and by which method? & E \\
\bottomrule
\end{tabularx}
\end{table}

\emph{Consistency and pitfalls.}
\cliso 3.1.1 and VDS 2.4.0, with DUL, the alignment module, PROV-O, SKOS and OWL-Time, are consistent and have no unsatisfiable class according to HermiT (version 1.4.5.456), also together with the example data.
A property that a module declares as an annotation property and its vocabulary as an object property, such as the SKOS mappings, is read as the latter; so read, the merge is in OWL~2~DL without OWL-Time, whose datatypes are outside OWL~2.
OOPS! (OntOlogy Pitfall Scanner!)~\cite{poveda2014oops} reports no critical pitfall on the terms of \cliso and VDS; the other pitfalls it reports, on the alignment module and minor ones, are deliberate or false positives (e.g., an equivalence suggested between \code{cliso:Projection} and \code{dul:Project}).

\emph{Metrics.}
Counting their own axioms, without imports, VDS~2.4.0 has 51 classes, 93 object and 12 datatype properties and 459 logical axioms, and uses 20 terms of DUL; \cliso~3.1.1 has 54 classes, 62 object properties, one datatype property and 293 logical axioms, and uses 18 terms of DUL.
Alone, VDS is in $\mathcal{SRIQ}(\mathcal{D})$ and \cliso in $\mathcal{ALCHI}(\mathcal{D})$; both are in $\mathcal{SRIQ}(\mathcal{D})$ with DUL.

\emph{Use.}
The CCKG uses both ontologies to describe about 2,800 simulations and 616,000 datasets of CMIP5, CORDEX-CMIP5 and UKCP18, with their models, scenarios, variables, grids and lineage, and the hazard types of a curated catalogue with their indicators from five catalogues of indices~\cite{cckg2026zenodo}.
In HACID, the CCKG was the data layer of a decision support system in which climate service experts plan the assessment of a climate case, described by its area, time frame, hazards and assets, which the system links to hazard types and indicators through \cliso.
The system was evaluated in February 2026 with eight independent experts from the Met Office and other institutions on eight climate cases derived from real requests: six of the ten workflows received were complete operational workflows, and the evaluation required no change to the ontologies~\cite{ceriani2026cckg}.

\section{Availability, Reusability, and Sustainability}\label{sec:availability}

Each ontology has a persistent IRI on w3id.org, which serves the OWL file (RDF/XML or Turtle) or the HTML documentation according to content negotiation, and a version IRI for each release; each release is archived on Zenodo with a DOI.
The sources are developed on GitHub (\url{https://github.com/hacid-project/cliso}, \url{https://github.com/hacid-project/vds}, the latter also for the alignment module), and the examples and the CQ queries are in the repository of \cliso.
The CCKG offers a SPARQL endpoint and dereferenceable IRIs, and archived dumps~\cite{cckg2026zenodo}.

\emph{Reusability.}
VDS is domain independent and can describe any data organised as variables over dimensional spaces; \cliso can be used for projections and observations of projects other than those of the CCKG, and its risk part for climate cases independently of the data part.
\emph{Maintenance.}
After the end of HACID, the authors maintain the ontologies on a best-effort basis, together with the CCKG, which uses them and drives their evolution; maintenance can be shared with a community of users as one forms, and issues and requests are tracked on the GitHub repositories.
The ontologies follow semantic versioning, and a term renamed or removed is kept as a deprecated term, equivalent to its replacement and annotated with \code{dcterms:isReplacedBy}.

\section{Conclusions}\label{sec:conclusions}

We presented \cliso, an ontology that connects the production of climate data with the knowledge of climate services, from projections and observations to hazards, impacts, vulnerabilities and risks, and the evolution of VDS, the ontology of variables and datasets on which it is based.
Ongoing work concerns the population of the risk part and of observations with general knowledge from authoritative sources, such as the impact and asset types of sectoral risk assessments, recurring phenomena and their monitoring indices, and the hazard classification of the United Nations Office for Disaster Risk Reduction (UNDRR) and the International Science Council (ISC)~\cite{undrr2020hazard}; the extension of the CCKG to the following generations of projections; and the alignment with the machine-readable controlled vocabularies of CMIP7.

\begin{credits}
\subsubsection{Supplemental Material Statement.} The ontologies, the VDS alignment module, the example data of the running example, the SPARQL queries of the CQs with the script that runs them and their results, and the reports of the quality checks are available from the repositories and Zenodo records given in Section~\ref{sec:availability}; the CCKG is available from its SPARQL endpoint and as archived dumps on Zenodo~\cite{cckg2026zenodo}.

\subsubsection{\ackname} This work was supported by the European Union through the Horizon Europe research and innovation programme within the context of the project HACID (Hybrid Human Artificial Collective Intelligence in Open-Ended Domains, grant agreement No~101070588) and the NextGenerationEU programme within the context of the project FOSSR (Fostering Open Science in Social Science Research) under NRRP Grant agreement n.~MUR IR0000008.
\subsubsection{\discintname} The authors have no competing interests to declare.
\subsubsection{Use of Generative AI.} Claude Opus 5.5, used through Claude Code, was utilized to generate sections of this Work including text, tables, figures and bibliographic entries, as well as code (SPARQL queries and scripts) and example data in the accompanying repositories. The ontologies, originally created by the authors, were also revised in sessions of Claude Code with Claude Opus 5.5 and, earlier, Claude Sonnet 5. All generated content was reviewed and revised by the authors.
\end{credits}

\bibliographystyle{splncs04}
\bibliography{refs}

\end{document}